\documentclass[conference]{IEEEtran}
\IEEEoverridecommandlockouts

\usepackage{cite}
\usepackage{amsmath,amssymb,amsfonts}
\usepackage{algorithmic}
\usepackage{graphicx}
\usepackage{textcomp}
\usepackage{xcolor}
\usepackage{booktabs}
\usepackage{tikz}
\usetikzlibrary{arrows.meta,positioning,chains}
\usepackage{url}
\usepackage[hidelinks]{hyperref}
\usepackage{eso-pic}
\AddToShipoutPictureFG*{%
  \AtPageUpperLeft{%
    \put(0,-25){\makebox[\paperwidth][c]{%
      \parbox{0.90\paperwidth}{\centering\footnotesize
      This preprint was accepted and presented at ICAICTA 2026.\\
      The published version is available at:
      \href{https://doi.org/10.1109/ICAICTA72237.2026.11811788}{doi:10.1109/ICAICTA72237.2026.11811788}.}}}%
  }%
}
\graphicspath{{images/}}
\def\BibTeX{{\rm B\kern-.05em{\sc i\kern-.025em b}\kern-.08em
    T\kern-.1667em\lower.7ex\hbox{E}\kern-.125emX}}

\begin{document}

\title{Evaluating Cross-Lingual Transfer of Pretrained Speech Separation Models to Bengali Using the BanglaMix-v1 Dataset}

\author{
\IEEEauthorblockN{
Saim Ahmed Emon\IEEEauthorrefmark{1},
Md. Mahim Babu\IEEEauthorrefmark{1},
Md. Mehedy Abu Hasan Alvi\IEEEauthorrefmark{1}\\
Akif Islam\IEEEauthorrefmark{1},
Raufun Nahar\IEEEauthorrefmark{2},
Md. Ekramul Hamid\IEEEauthorrefmark{1}
}
\IEEEauthorblockA{
saimahmedemon7@gmail.com,\;
mahimbabu111111@gmail.com,\;
alvee.rucse@gmail.com\\
iamakifislam@gmail.com,\;
nahar@anan-nct.ac.jp,\;
ekram\_hamid@ru.ac.bd
}
\IEEEauthorblockA{
\IEEEauthorrefmark{1}\textit{Department of Computer Science and Engineering,
University of Rajshahi, Rajshahi, Bangladesh}\\
\IEEEauthorrefmark{2}\textit{National Institute of Technology, Anan College,
Tokushima, Japan}
}
}

\maketitle

\begin{abstract}
Reliable separation of overlapping Bengali speech remains challenging
because existing pretrained systems are developed primarily on English
corpora, while Bengali-specific separation resources remain scarce. To
the best of our knowledge, this work introduces \emph{BanglaMix-v1}, the
first dedicated Bengali speech-separation dataset. It comprises 156
speakers and 49.80 hours of retained source speech, organized into
speaker-disjoint partitions with a single two-speaker training
configuration and four test variants defined by maximum-overlap caps of
25\%, 50\%, 75\%, and 100\%. Among the evaluated pretrained systems,
MossFormer2-SS-16k achieved the strongest zero-shot performance on our dataset, with a mean SI-SDRi of 20.37~dB across the four test
variants. Full-parameter fine-tuning of MossFormer2 on the BanglaMix-v1
training set generated with a 100\% maximum-overlap condition increased
the mean SI-SDRi to 22.03~dB, yielding an absolute gain of 1.66~dB over
the zero-shot baseline. Among the four test variants, the 25\%
maximum-overlap variant produced the best performance, reaching
23.42~dB SI-SDRi, and showed the largest absolute gain of 1.99~dB over
the zero-shot baseline. These findings demonstrate the value of Bengali-specific separation data and show that target-language adaptation improves MossFormer2 performance across the evaluated overlap conditions.
\end{abstract}


\section{Introduction}

Overlapping speech is common in meetings, classrooms, interviews, and
public environments. Speech separation estimates the individual speaker
signals from a single-channel mixture \cite{hershey2016deep}. It can
improve downstream tasks such as automatic speech recognition (ASR),
speaker diarization, multi-speaker transcription, and meeting
summarization \cite{raj2021integration}.

Progress in speech separation has been driven by standardized English
benchmarks. WSJ0-2mix and WSJ0-3mix established widely used evaluation
settings for two- and three-speaker speech separation, respectively
\cite{hershey2016deep}, while LibriMix expanded this framework with
larger clean and noisy two- and three-speaker configurations
\cite{cosentino2020librimix}. These datasets supported the development
of time-domain architectures such as Conv-TasNet \cite{luo2019convtasnet},
DPRNN \cite{luo2020dprnn}, SepFormer \cite{subakan2021sepformer}, and
MossFormer2 \cite{zhao2024mossformer2}. However, their publicly available
pretrained checkpoints are developed mainly using English speech. Prior
work has shown that speech-separation performance can be affected by
mismatches in language, speaker characteristics, recording channel, and
acoustic environment \cite{wang2022languagechannel,borsdorf2025lowresource}.
Differences in overlap patterns between training and real conversational
speech may introduce further generalization challenges
\cite{chen2020continuous}. These factors may therefore affect the transfer
of English-trained models to Bengali mixtures. Recent multilingual and
low-resource studies indicate growing interest in extending speech
separation beyond conventional English benchmarks
\cite{borsdorf2021globalphone,borsdorf2025lowresource}. 

Bengali speech resources such as Bengali Common Voice
\cite{alam2022bengalicv} and OOD-Speech \cite{rakib2023oodspeech}
primarily support ASR through audio--transcription pairs. They do not
provide multi-speaker mixtures with aligned clean source signals or
standardized separation partitions. Consequently, the zero-shot
performance of modern pretrained separation models on Bengali speech and
the benefit of Bengali-specific adaptation remain insufficiently studied.

To address this gap, we present a systematic study based on
\emph{BanglaMix-v1}, our newly constructed, speaker-disjoint Bengali
speech-separation dataset that, to the best of our knowledge, represents
one of the largest resources of its kind for Bengali. The dataset contains
two-speaker mixtures generated under controlled overlap conditions. We
benchmark representative pretrained speech-separation architectures in a
zero-shot setting and subsequently adapt the best-performing model to
Bengali speech through full-parameter fine-tuning.

The main contributions of this work are summarized as follows:
\begin{enumerate}
    \item We collect and construct \emph{BanglaMix-v1}, a Bengali
    speech-separation dataset containing 156 speakers and 49.80~h of
    retained source speech. Every mixture combines utterances from two
    distinct speakers, and four test variants are defined by
    maximum-overlap conditions of 25\%, 50\%, 75\%, and 100\%.
    \item We establish a unified zero-shot benchmark of five pretrained
    checkpoints on Bengali speech and analyze their performance across
    the four maximum-overlap test variants.
    \item We fully fine-tune the strongest reported zero-shot model and
    demonstrate consistent improvements across all four test variants.
\end{enumerate}

\section{Related Work}
\label{sec:related_work}

Bengali speech research has primarily focused on automatic speech
recognition, speaker identification, and diarization. Bengali Common Voice
and OOD-Speech provide large audio--transcription corpora for ASR
\cite{alam2022bengalicv,rakib2023oodspeech}, while Bengali-Loop extends
this direction to long-form speech and speaker-turn annotation
\cite{tabib2026bengaliloop}. These resources do not provide overlapping
speech mixtures paired with the isolated waveform of each speaker and
therefore cannot support supervised speaker separation.

Some Bengali speech-processing systems have applied Demucs or HTDemucs to
suppress music and background interference before ASR or diarization
\cite{chowdhury2026robust,sakib2026shobdosetu}. However, these methods
perform vocal--background separation rather than recovering the signals of
simultaneously active speakers. They also do not report standard
speaker-separation metrics or comparisons across pretrained separation
architectures.

Most speech-separation research has been developed and evaluated using
English corpora. WSJ0-2mix established a standard two-speaker benchmark
and supported early deep-clustering and permutation-invariant approaches
\cite{hershey2016deep,kolbaek2017upit}. WHAM! and WHAMR! extended this
setting with environmental noise and reverberation
\cite{wichern2019wham,maciejewski2020whamr}, while LibriMix introduced
larger two- and three-speaker configurations at multiple sampling rates
\cite{cosentino2020librimix}. LibriCSS further considered partially
overlapped continuous speech in meeting-like conditions
\cite{chen2020continuous}.

These benchmarks supported the transition from time--frequency masking to
end-to-end time-domain separation. Conv-TasNet introduced a learned
waveform encoder and temporal convolutional separator
\cite{luo2019convtasnet}. DPRNN used alternating intra- and inter-chunk
recurrent modeling \cite{luo2020dprnn}, SepFormer adopted dual-path
Transformer blocks \cite{subakan2021sepformer}, and MossFormer2 combined
attention with sequential memory modeling \cite{zhao2024mossformer2}.
Multilingual resources such as GlobalPhoneMS2 have also been used to study
cross-lingual separation, but Bengali is not included
\cite{borsdorf2021globalphone}. Low-resource studies further indicate that
target-language fine-tuning can improve pretrained separation models,
although Bengali has not been evaluated \cite{borsdorf2025lowresource}.
Direct comparison is difficult because these studies differ in language,
data, mixture conditions, and evaluation metrics.

\subsection{Research Gap}
Existing Bengali speech resources mainly support ASR or diarization and do
not provide aligned two-speaker mixtures for speech separation
\cite{alam2022bengalicv,rakib2023oodspeech,tabib2026bengaliloop}. To the
best of our knowledge, \emph{BanglaMix-v1} is the first dedicated,
speaker-disjoint Bengali speech-separation dataset. Prior work has also not
systematically evaluated pretrained separation models or Bengali-specific
fine-tuning across different maximum-overlap test variants. This study
addresses these gaps through a common benchmark and adaptation protocol.

\section{Methodology}
\label{sec:methodology}

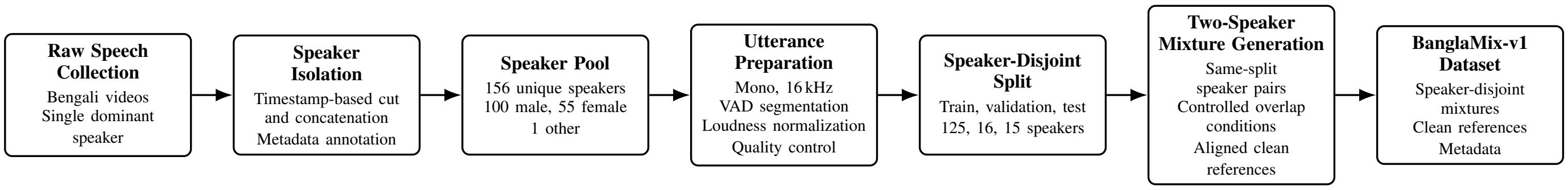
\begin{figure*}[!t]
\centering
\resizebox{\textwidth}{!}{%
\begin{tikzpicture}[
  font=\footnotesize,
  box/.style={draw=black,text=black,rounded corners=3pt,thick,
    minimum height=1.75cm,text width=2.45cm,align=center,inner sep=4pt},
  arr/.style={-{Latex[length=2.5mm]},thick,draw=black},
  node distance=6mm]
\node[box] (n1) {\textbf{Raw Speech}\\\textbf{Collection}\\[2pt]
\scriptsize Bengali videos\\\scriptsize Single dominant\\\scriptsize speaker};
\node[box, right=of n1] (n2) {\textbf{Speaker}\\\textbf{Isolation}\\[2pt]
\scriptsize Timestamp-based cut\\\scriptsize and concatenation\\\scriptsize Metadata annotation};
\node[box, right=of n2] (n3) {\textbf{Speaker Pool}\\[2pt]
\scriptsize 156 unique speakers\\\scriptsize 100 male, 55 female\\\scriptsize 1 other};
\node[box, right=of n3] (n4) {\textbf{Utterance}\\\textbf{Preparation}\\[2pt]
\scriptsize Mono, 16\,kHz\\\scriptsize VAD segmentation\\\scriptsize Loudness normalization\\\scriptsize Quality control};
\node[box, right=of n4] (n5) {\textbf{Speaker-Disjoint}\\\textbf{Split}\\[2pt]
\scriptsize Train, validation, test\\\scriptsize 125, 16, 15 speakers};
\node[box, right=of n5] (n6) {\textbf{Two-Speaker}\\\textbf{Mixture Generation}\\[2pt]
\scriptsize Same-split speaker pairs\\\scriptsize Controlled overlap conditions\\\scriptsize Aligned clean references};
\node[box, right=of n6] (n7) {\textbf{BanglaMix-v1}\\\textbf{Dataset}\\[2pt]
\scriptsize Speaker-disjoint mixtures\\\scriptsize Clean references\\\scriptsize Metadata};
\draw[arr] (n1)--(n2); \draw[arr] (n2)--(n3); \draw[arr] (n3)--(n4);
\draw[arr] (n4)--(n5); \draw[arr] (n5)--(n6); \draw[arr] (n6)--(n7);
\end{tikzpicture}%
}
\caption{Construction pipeline of the BanglaMix-v1 dataset, from Bengali speech
collection and target-speaker isolation to speaker-disjoint two-speaker mixture
generation with aligned clean references.}
\label{fig:dataset_pipeline}
\end{figure*}

\subsection{Dataset Construction and Speaker-Disjoint Partitioning}
\label{subsec:banglamix_construction}
BanglaMix-v1 was constructed for single-channel Bengali speech separation.
Source recordings were collected from publicly available Bengali videos containing a clearly identifiable target speaker and no prominent background music. Necessary permissions for academic research use were obtained directly
from the relevant content creators, and permission records are retained
by the authors. As the permissions are source-specific, the audio is not
intended for unrestricted public release but may be shared upon reasonable
request where permitted. Metadata and mixture-generation scripts may be
released separately.

\begin{table}[!t]
\caption{BanglaMix-v1 Source-Speech Summary}
\label{tab:source_summary}
\centering
\footnotesize
\renewcommand{\arraystretch}{1.05}
\begin{tabular*}{\columnwidth}{@{\extracolsep{\fill}}lr@{}}
\toprule
\textbf{Property} & \textbf{Value} \\
\midrule
Unique speakers & 156 \\
Male / female / other & 100 / 55 / 1 \\
Young / middle-aged / senior & 102 / 41 / 13 \\
Isolated source recordings & 60.789 h \\
Retained valid speech & 49.801 h \\
Retention rate & 81.92\% \\
Source utterances & 26,747 \\
Mean utterance duration & 6.703 s \\
Median utterance duration & 5.340 s \\
Utterance-duration range & 2.012--14.998 s \\
\bottomrule
\end{tabular*}
\end{table}

\begin{table}[!b]
\caption{Speaker-Disjoint Source-Speech Partitions}
\label{tab:partitions}
\centering
\scriptsize
\renewcommand{\arraystretch}{1.05}
\begin{tabular*}{\columnwidth}{@{\extracolsep{\fill}}lrrrr@{}}
\toprule
\textbf{Split} & \textbf{Spk.} & \textbf{M/F/O} & \textbf{Utterances} & \textbf{Speech (h)} \\
\midrule
Train & 125 & 80/44/1 & 21,612 & 40.222 \\
Validation & 16 & 10/6/0 & 2,367 & 5.080 \\
Test & 15 & 10/5/0 & 2,768 & 4.499 \\
Total & 156 & 100/55/1 & 26,747 & 49.801 \\
\bottomrule
\end{tabular*}
\end{table}

All retained recordings were converted to mono 16-kHz waveforms.
Voice-activity-based and silence-aware segmentation was applied, followed by
loudness normalization to $-27$ LUFS and quality control. The complete
construction procedure is illustrated in Fig.~\ref{fig:dataset_pipeline},
while the speaker distribution, retained speech duration, and utterance
statistics are summarized in Table~\ref{tab:source_summary}.

Speakers were partitioned before mixture generation into 125 training, 16
validation, and 15 test speakers. Let $S_{\mathrm{tr}}$, $S_{\mathrm{va}}$,
and $S_{\mathrm{te}}$ denote the three speaker sets. The partitioning
satisfies
\begin{equation}
S_{\mathrm{tr}}\cap S_{\mathrm{va}} =
S_{\mathrm{tr}}\cap S_{\mathrm{te}} =
S_{\mathrm{va}}\cap S_{\mathrm{te}} = \emptyset,
\end{equation}
and mixtures were generated only from speakers belonging to the same
partition. This protocol prevents speaker-identity leakage and enables
evaluation on previously unseen speakers. The partition statistics are
reported in Table~\ref{tab:partitions}.

\subsection{Two-Speaker Mixture Generation}
\label{subsec:mixture_configuration}

\begin{figure}[!t]
    \centering
    \includegraphics[width=0.9\columnwidth]{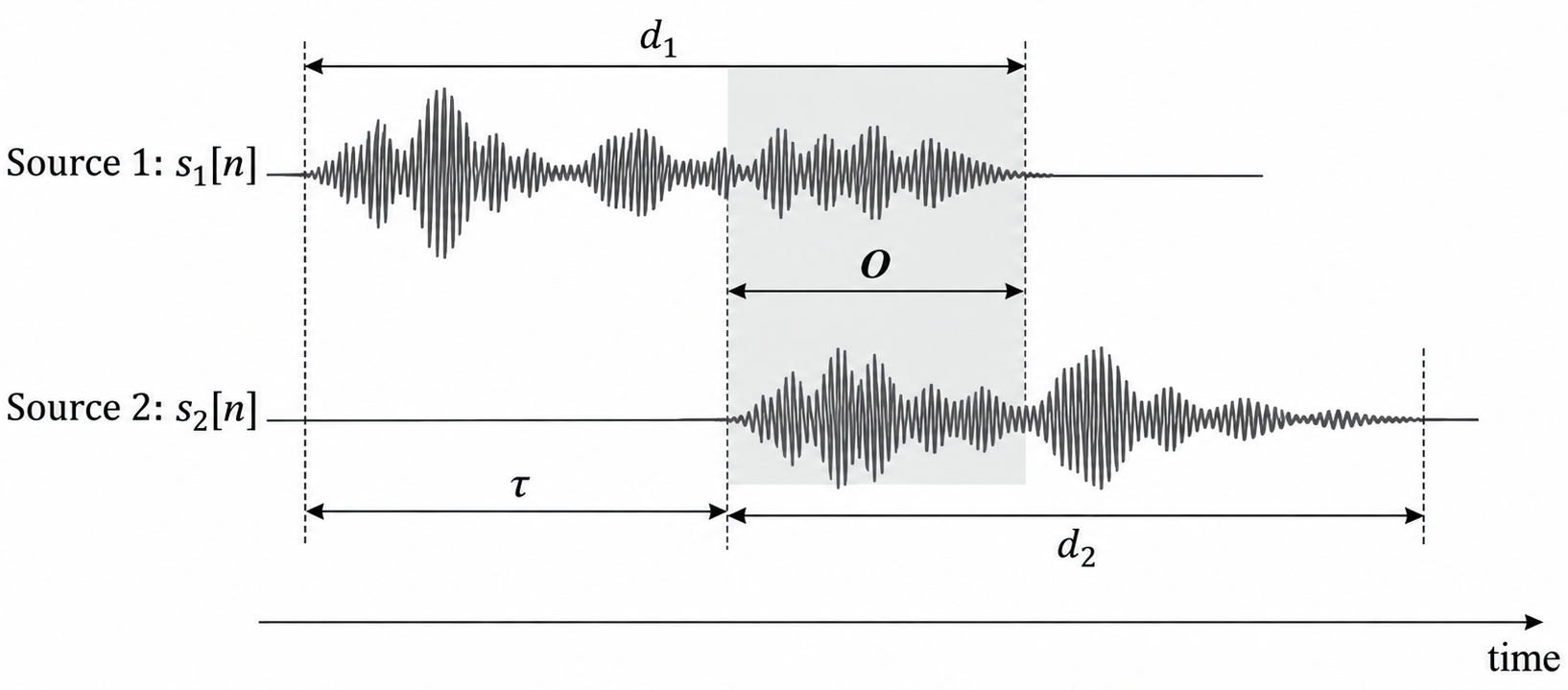}
    \caption{Temporal offset $\tau$ and overlap duration $O$ in
    two-speaker mixture generation.}
    \label{fig:overlap_illustration}
\end{figure}

Each mixture combined one utterance from each of two distinct speakers
within the same partition. Let $s_1[n]$ and $s_2[n]$ have durations
$d_1$ and $d_2$, with the second source starting at offset $\tau\geq0$.
The temporal relationship between the two sources is illustrated in
Fig.~\ref{fig:overlap_illustration}.

The realized overlap ratio was computed as

\begin{equation}
\rho =
\frac{\max(0,\min(d_1,\tau+d_2)-\tau)}
{\max(d_1,\tau+d_2)}.
\end{equation}

For a maximum-overlap condition
$r\in\{0.25,0.50,0.75,1.00\}$, the offset was selected as

\begin{equation}
\tau =
\begin{cases}
\max\!\left(0,\dfrac{d_1-rd_2}{1+r}\right),
& d_2 \geq r d_1,\\[3pt]
d_1(1-r), & \text{otherwise.}
\end{cases}
\end{equation}

Because utterance durations differed, $r$ denotes a maximum-overlap
condition rather than an exact realized percentage. The realized overlap
ratio $\rho$ was therefore stored for every mixture.

The second source received a random relative gain
$\alpha=10^{\Delta/20}$, where $\Delta\sim\mathcal{U}(-5,5)$ dB.
After temporal alignment and zero-padding, the mixture was generated as

\begin{equation}
y[n]=g\left(s_1[n]+\alpha s_2[n-k]\right),
\qquad k=\operatorname{round}(\tau f_s),
\end{equation}

where $f_s=16{,}000$ Hz and $g$ is a common scaling factor used to
prevent clipping. Each mixture was stored with its clean references and
metadata.

The training and validation sets contained 25,000 and 3,125 mixtures,
respectively, under the 100\% maximum-overlap condition. Four test
variants of 3,125 mixtures each used the 25\%, 50\%, 75\%, and 100\%
conditions. Their realized overlap and duration statistics are reported
in Table~\ref{tab:two_speaker_config}.

\begin{table}[!t]
\caption{Two-Speaker Maximum-Overlap Test Variants}
\label{tab:two_speaker_config}
\centering
\footnotesize
\renewcommand{\arraystretch}{1.05}
\begin{tabular*}{\columnwidth}{@{\extracolsep{\fill}}lrr@{}}
\toprule
\textbf{Maximum-Overlap Condition} & \textbf{Mean Overlap} & \textbf{Mean Duration} \\
\midrule
25\% & 24.352\% & 11.999 s \\
50\% & 41.558\% & 10.592 s \\
75\% & 51.799\% & 9.957 s \\
100\% & 55.893\% & 9.739 s \\
\bottomrule
\end{tabular*}
\end{table}

\subsection{Evaluated Pretrained Systems}
\label{subsec:evaluated_models}
Five publicly available two-speaker checkpoints based on Conv-TasNet
\cite{luo2019convtasnet}, DPRNN-TasNet \cite{luo2020dprnn}, SepFormer
\cite{subakan2021sepformer}, and MossFormer2 \cite{zhao2024mossformer2} were
evaluated. Their sampling rates and pretraining conditions are summarized in
Table~\ref{tab:model_variants}. Each checkpoint was evaluated at its native
sampling rate; BanglaMix-v1 audio was resampled only for the 8-kHz systems.
Because the checkpoints differ in architecture, pretraining data,
implementation, and configuration, the benchmark compares complete pretrained
systems rather than controlled architecture-only variants. All evaluations
were treated as zero-shot transfer to Bengali speech.

\begin{table}[!t]
\caption{Pretrained Two-Speaker Systems Used in the Benchmark}
\label{tab:model_variants}
\centering
\scriptsize
\renewcommand{\arraystretch}{1.08}
\begin{tabular*}{\columnwidth}{@{\extracolsep{\fill}}p{2.70cm}cp{3.00cm}@{}}
\toprule
\textbf{Checkpoint} & \textbf{SR} & \textbf{Pretraining Condition} \\
\midrule
MossFormer2-SS-16k \cite{alibaba_mossformer2_ss16k} & 16 kHz & Large-scale open-source and private data \\
SepFormer-WHAMR-16k \cite{speechbrain_sepformer_whamr16k} & 16 kHz & Noisy and reverberant WHAMR! \\
Conv-TasNet-Libri2Mix-16k \cite{asteroid_convtasnet_libri2mix16k} & 16 kHz & Clean Libri2Mix \\
SepFormer-WSJ0Mix-8k \cite{speechbrain_sepformer_wsj02mix} & 8 kHz & Clean WSJ0-2mix \\
DPRNN-TasNet-WHAM-8k \cite{asteroid_dprnn_wham8k} & 8 kHz & Clean WHAM! \\
\bottomrule
\end{tabular*}
\end{table}

\subsection{Zero-Shot Benchmarking and Bengali Adaptation}
\label{subsec:benchmark_adaptation}
All pretrained checkpoints were first evaluated without parameter updates on
the same four speaker-disjoint BanglaMix-v1 test variants. This procedure
established zero-shot baselines and measured the transfer of complete
pretrained systems to Bengali two-speaker mixtures.

The strongest zero-shot system, ClearVoice MossFormer2-SS-16k
\cite{zhao2025clearervoice}, was initialized from its publicly available
pretrained checkpoint and adapted through full-parameter fine-tuning. Training
used only the BanglaMix-v1 training set generated with a 100\% maximum-overlap
cap, while model selection used the corresponding validation set. The model
received a single-channel mixture waveform and produced two separated source
estimates at 16 kHz. The selected model was subsequently evaluated on all four
maximum-overlap test variants to assess both training-matched performance and
generalization to lower-overlap-cap conditions.

\subsection{Evaluation Metrics}
\label{subsec:evaluation_metrics}
For each mixture, the output permutation maximizing the average source-level
SI-SDR was selected. Scale-invariant signal-to-distortion ratio improvement
(SI-SDRi) was used as the primary metric:
\begin{equation}
\mathrm{SI\text{-}SDRi}=\mathrm{SI\text{-}SDR}(\hat{s},s)-\mathrm{SI\text{-}SDR}(y,s),
\end{equation}
where $\hat{s}$, $s$, and $y$ denote the estimated source, clean reference, and
unprocessed mixture, respectively. PESQ and STOI were also reported to assess
perceptual quality and intelligibility. Scores were averaged across both
separated sources and all 3,125 mixtures in each test variant.

Fine-tuned and zero-shot SI-SDRi scores were compared using paired one-sided
Wilcoxon signed-rank tests. Separate tests were conducted for the four
maximum-overlap variants, with Holm correction for multiple comparisons. Mean
paired gains and 95\% bootstrap confidence intervals were also reported.

\section{Experimental Setup}
\label{sec:experimental_setup}

All experiments used the speaker-disjoint partitions described in
Section~\ref{subsec:banglamix_construction}. The five pretrained systems
were evaluated on all four test variants using their official preprocessing
procedures and native sampling rates, with resampling applied only to the
8-kHz models.

MossFormer2-SS-16k was fully fine-tuned using the official ClearVoice
implementation. Training used 25,000 mixtures under the 100\%
maximum-overlap condition, with model selection based on the corresponding
validation set. The best checkpoint from the 30-epoch run was evaluated on
all four test variants. Table~\ref{tab:finetuning_config} summarizes the
training configuration.

\begin{table}[!t]
\caption{MossFormer2-SS-16k Fine-Tuning Configuration}
\label{tab:finetuning_config}
\centering
\scriptsize
\renewcommand{\arraystretch}{1.08}
\begin{tabular*}{\columnwidth}
{@{\extracolsep{\fill}}p{3.05cm}p{4.15cm}@{}}
\toprule
\textbf{Setting} & \textbf{Value} \\
\midrule
Initialization
& Pretrained ClearVoice MossFormer2-SS-16k \\

Training / validation
& 25,000 / 3,125 mixtures; 100\% maximum-overlap condition \\

Sampling rate
& 16 kHz \\

Epochs
& 30 \\

Learning rate
& $5\times10^{-5}$ \\

Weight decay
& $1\times10^{-5}$ \\

Physical / effective batch size
& 1 / 4 \\

Maximum segment length
& 2 s \\

Gradient clipping norm
& 10.0 \\

Random seed
& 777 \\

Checkpoint selection
& Best validation checkpoint from the 30-epoch run \\
\bottomrule
\end{tabular*}
\end{table}

\section{Results and Discussion}
\label{sec:results}

\subsection{Zero-Shot Inference and Overlap Analysis}
\label{subsec:zeroshot_results}

Table~\ref{tab:zeroshot_by_overlap} reports the zero-shot performance of
the five pretrained checkpoints across the four maximum-overlap test
variants.

\begin{table}[!b]
\caption{Zero-Shot Results Across Maximum-Overlap Test Variants}
\label{tab:zeroshot_by_overlap}
\centering
\scriptsize
\renewcommand{\arraystretch}{1.05}
\begin{tabular*}{\columnwidth}
{@{\extracolsep{\fill}}lcrrr@{}}
\toprule
\textbf{Model} &
\textbf{Overlap Cap} &
\shortstack{\textbf{SI-SDRi}\\\textbf{(dB)}} &
\textbf{PESQ} &
\textbf{STOI} \\
\midrule
MossFormer2
& 25\%  & \textbf{21.43} & \textbf{3.348} & \textbf{0.974} \\
& 50\%  & \textbf{20.34} & \textbf{3.132} & \textbf{0.968} \\
& 75\%  & \textbf{19.97} & \textbf{3.081} & \textbf{0.967} \\
& 100\% & \textbf{19.72} & \textbf{3.102} & \textbf{0.966} \\
\midrule
Conv-TasNet
& 25\%  & 16.29 & 2.862 & 0.949 \\
& 50\%  & 14.77 & 2.459 & 0.932 \\
& 75\%  & 14.29 & 2.363 & 0.926 \\
& 100\% & 13.96 & 2.374 & 0.923 \\
\midrule
SepFormer (8 kHz)
& 25\%  & 10.29 & 2.337 & 0.923 \\
& 50\%  & 10.54 & 2.155 & 0.911 \\
& 75\%  & 10.78 & 2.120 & 0.908 \\
& 100\% & 10.69 & 2.128 & 0.907 \\
\midrule
SepFormer (16 kHz)
& 25\%  & 5.98 & 1.728 & 0.877 \\
& 50\%  & 6.06 & 1.641 & 0.869 \\
& 75\%  & 6.07 & 1.628 & 0.866 \\
& 100\% & 6.05 & 1.646 & 0.866 \\
\midrule
DPRNN-TasNet
& 25\%  & 3.76 & 1.762 & 0.836 \\
& 50\%  & 4.79 & 1.654 & 0.831 \\
& 75\%  & 5.19 & 1.627 & 0.828 \\
& 100\% & 4.99 & 1.617 & 0.824 \\
\bottomrule
\end{tabular*}
\end{table}

\begin{table*}[!t]
\caption{Reported English-Benchmark Scores (SI-SNRi/SI-SDRi) and
Mean BanglaMix-v1 Zero-Shot SI-SDRi}
\label{tab:english_bengali_comparison}
\centering
\scriptsize
\renewcommand{\arraystretch}{1.08}
\begin{tabular*}{\textwidth}
{@{\extracolsep{\fill}}p{3.45cm}p{2.50cm}ccr@{}}
\toprule
&
\multicolumn{3}{c}{\textbf{Reported English Reference}} &
\textbf{BanglaMix-v1 Zero-Shot Mean} \\
\cmidrule(lr){2-4}
\cmidrule(lr){5-5}
\textbf{Model} &
\textbf{Benchmark} &
\textbf{Metric} &
\textbf{Score (dB)} &
\textbf{SI-SDRi (dB)} \\
\midrule
MossFormer2-SS-16k
\cite{zhao2025clearervoice}
& WSJ0-2Mix
& SI-SNRi
& 22.00
& \textbf{20.37} \\

Conv-TasNet-Libri2Mix-16k
\cite{asteroid_convtasnet_libri2mix16k}
& Libri2Mix min
& SI-SDRi
& 15.24
& 14.83 \\

SepFormer-WSJ0Mix-8k
\cite{speechbrain_sepformer_wsj02mix}
& WSJ0-2Mix
& SI-SNRi
& 22.40
& 10.58 \\

SepFormer-WHAMR-16k
\cite{speechbrain_sepformer_whamr16k}
& WHAMR!
& SI-SNRi
& 13.50
& 6.04 \\

DPRNN-TasNet-WHAM-8k
\cite{asteroid_dprnn_wham8k}
& WHAM! clean
& SI-SDRi
& 19.32
& 4.68 \\
\bottomrule
\end{tabular*}
\end{table*}

MossFormer2-SS-16k achieved the strongest overall zero-shot performance,
with mean scores of 20.37~dB SI-SDRi, 3.166 PESQ, and 0.969 STOI.
Conv-TasNet-Libri2Mix-16k ranked second with a mean SI-SDRi of
14.83~dB, while the remaining checkpoints produced substantially lower
scores. Because the systems differ in pretraining data, sampling rate,
implementation, and configuration, these rankings compare complete
pretrained systems rather than controlled architectural variants.

\begin{figure}[!t]
    \centering
    \includegraphics[width=0.6\columnwidth]
    {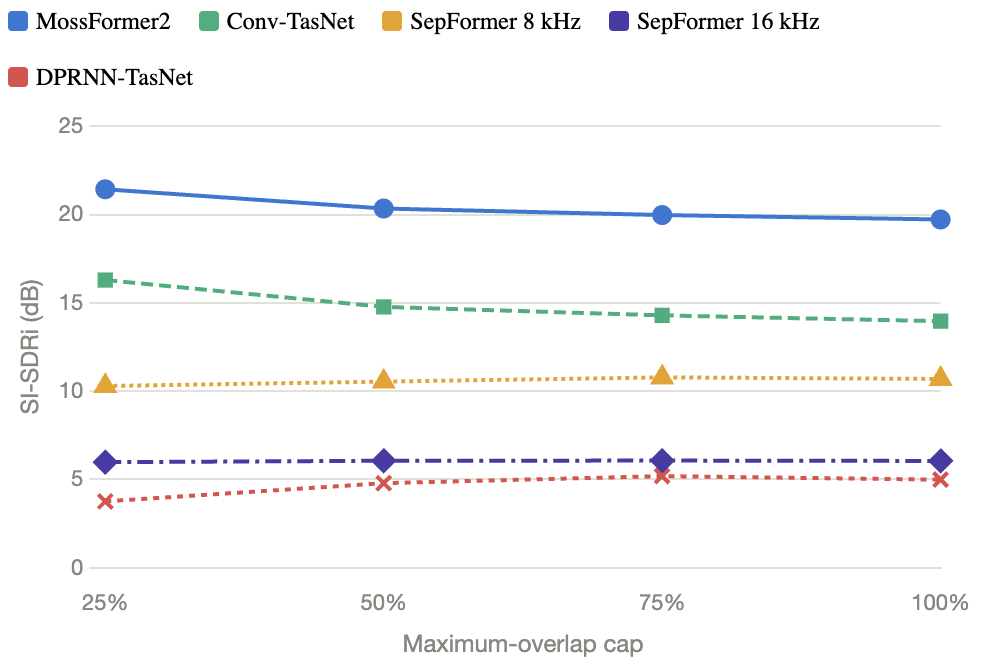}
\caption{Zero-shot SI-SDRi across the four maximum-overlap test variants.
MossFormer2 and Conv-TasNet show the clearest reduction as the overlap
cap increases, while the remaining checkpoints exhibit smaller or
non-monotonic changes.}
    \label{fig:zeroshot_overlap_trend}
\end{figure}

Figure~\ref{fig:zeroshot_overlap_trend} summarizes the variation in
zero-shot SI-SDRi across the four maximum-overlap test variants.

MossFormer2-SS-16k decreased from 21.43~dB under the 25\% condition to
19.72~dB under the 100\% cap, while Conv-TasNet decreased from
16.29 to 13.96~dB. In contrast, both SepFormer checkpoints and
DPRNN-TasNet showed smaller or non-monotonic SI-SDRi changes. These
results indicate that sensitivity to increasing permitted overlap varies
across pretrained systems, although the observed patterns may also
reflect differences in their original training conditions.

Table~\ref{tab:english_bengali_comparison} provides a contextual
comparison between each checkpoint's reported English-benchmark result
and its mean zero-shot SI-SDRi on BanglaMix-v1. Because the source
benchmarks use different datasets, evaluation conditions, and either
SI-SNRi or SI-SDRi, these values are not directly comparable.

The reported source-benchmark values were numerically higher than the
corresponding BanglaMix-v1 results for all five checkpoints. MossFormer2
and Conv-TasNet showed comparatively smaller differences, whereas the
SepFormer and DPRNN-TasNet checkpoints showed larger gaps. These
differences should not be interpreted as controlled estimates of
language-specific degradation, but they illustrate substantial variation
in zero-shot transfer to Bengali speech.

\subsection{Fine-Tuning and Adaptation Gains}
\label{subsec:finetuning_results}

\begin{figure}[!t]
\centering
\includegraphics[width=0.9\columnwidth]{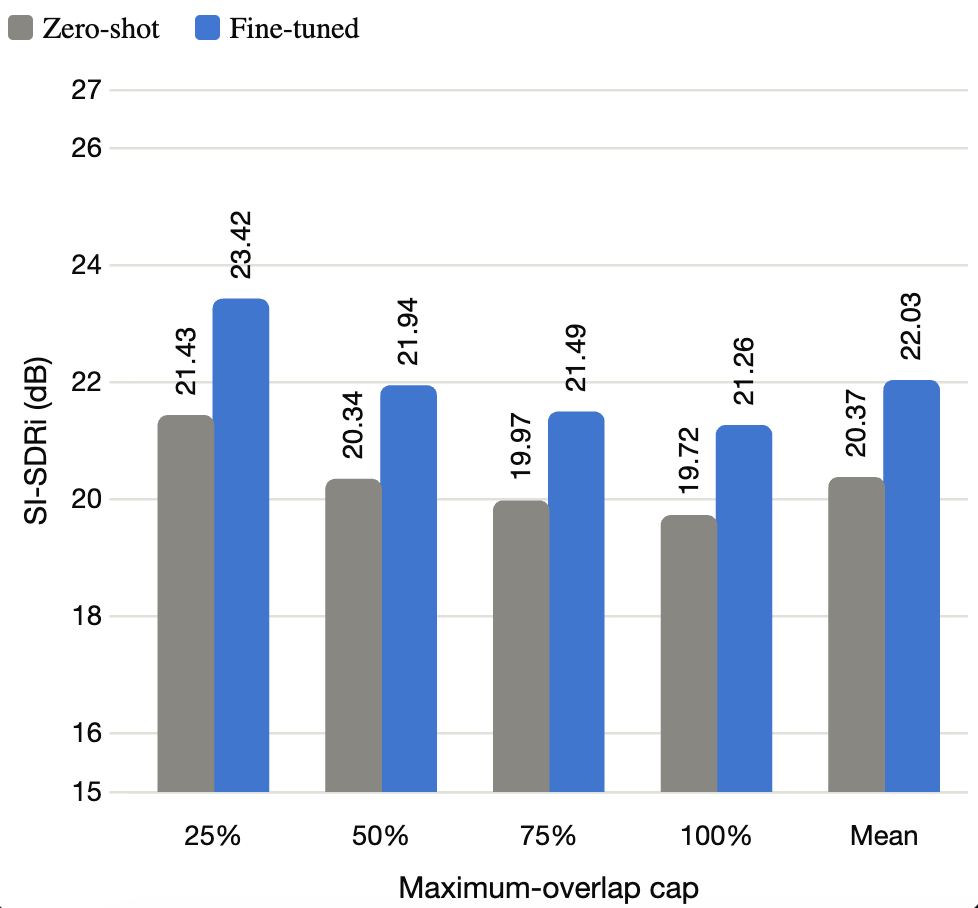}
\caption{Zero-shot and fine-tuned MossFormer2-SS-16k SI-SDRi across the four
maximum-overlap test variants and their mean.}
\label{fig:finetuning_gain}
\end{figure}

The best validation checkpoint from the complete 30-epoch MossFormer2-SS-16k
fine-tuning run, obtained at epoch 29, was evaluated on all four
maximum-overlap test variants without further adaptation. Figure~\ref{fig:finetuning_gain}
visualizes the SI-SDRi improvement, while Table~\ref{tab:finetuned_by_overlap}
reports the corresponding SI-SDRi, PESQ, and STOI results.

\begin{table}[!t]
\caption{Zero-Shot and Fine-Tuned MossFormer2-SS-16k Results}
\label{tab:finetuned_by_overlap}
\centering
\scriptsize
\renewcommand{\arraystretch}{1.08}
\begin{tabular*}{\columnwidth}
{@{\extracolsep{\fill}}lrrrrr@{}}
\toprule
&
\multicolumn{3}{c}{\textbf{SI-SDRi (dB)}} &
\textbf{PESQ} &
\textbf{STOI} \\
\cmidrule(lr){2-4}
\shortstack{\textbf{Overlap}\\\textbf{Cap}} &
\textbf{ZS} &
\textbf{FT} &
\textbf{Gain} &
&
\\
\midrule
25\%  & 21.43 & 23.42 & +1.99 & 3.705 & 0.982 \\
50\%  & 20.34 & 21.94 & +1.60 & 3.447 & 0.975 \\
75\%  & 19.97 & 21.49 & +1.52 & 3.381 & 0.973 \\
100\% & 19.72 & 21.26 & +1.54 & 3.407 & 0.973 \\
\bottomrule
\end{tabular*}
\end{table}

\begin{table}[!t]
\caption{Paired Per-Mixture SI-SDRi Gains and Significance Tests}
\label{tab:significance_test}
\centering
\scriptsize
\renewcommand{\arraystretch}{1.08}
\begin{tabular*}{\columnwidth}
{@{\extracolsep{\fill}}lrrrc@{}}
\toprule
\shortstack{\textbf{Overlap}\\\textbf{Cap}} &
\shortstack{\textbf{Mean Gain}\\\textbf{(dB)}} &
\shortstack{\textbf{95\% CI}\\\textbf{(dB)}} &
\shortstack{\textbf{Improved}\\\textbf{Mixtures}} &
\shortstack{\textbf{Holm-Adjusted}\\$\boldsymbol{p}$} \\
\midrule
25\%  & 1.985 & [1.860, 2.112] & 2,907/3,125 & $<0.001$ \\
50\%  & 1.597 & [1.496, 1.699] & 2,889/3,125 & $<0.001$ \\
75\%  & 1.522 & [1.426, 1.619] & 2,899/3,125 & $<0.001$ \\
100\% & 1.539 & [1.449, 1.630] & 2,902/3,125 & $<0.001$ \\
\midrule
All   & 1.661 & [1.608, 1.713] & 11,597/12,500 & -- \\
\bottomrule
\end{tabular*}
\end{table}

Fine-tuning improved SI-SDRi under every maximum-overlap cap. The largest gain
was 1.99~dB under the 25\% cap, followed by gains of 1.60, 1.52, and 1.54~dB
under the 50\%, 75\%, and 100\% caps, respectively. The adapted model achieved
its highest SI-SDRi of 23.42~dB under the 25\% condition and remained above
21~dB across all four test variants. Averaged across the variants, SI-SDRi
increased from 20.37 to 22.03~dB, corresponding to an absolute gain of 1.66~dB
and a relative numerical improvement of 8.15\%. Mean PESQ increased from 3.166
to 3.485, while mean STOI increased from 0.969 to 0.976.

Although fine-tuning used only mixtures generated with a 100\%
maximum-overlap cap, improvements were observed under every test variant.
Bengali-specific adaptation therefore generalized beyond the training-matched
condition.

The paired results in Table~\ref{tab:significance_test} confirm that the
improvement was consistent across individual mixtures. All four
one-sided Wilcoxon signed-rank tests remained significant after Holm
correction ($p<0.001$). Across 12,500 paired mixtures, the mean gain was
1.661~dB with a 95\% confidence interval of [1.608, 1.713]~dB, and
SI-SDRi improved for 11,597 mixtures (92.78\%). Thus, the average
improvement was broadly distributed rather than being driven by a small
subset of mixtures.

\section{Limitations and Future Work}

This study is limited to clean, single-channel, two-speaker Bengali
mixtures. Only the strongest zero-shot system, MossFormer2-SS-16k, was
fine-tuned using one configuration and one random seed. Therefore, the
adaptation gains are specific to the evaluated model and setting, while the
per-mixture statistical tests do not measure variability across independent
training runs.

Future work will consider additional architectures, repeated-seed training,
three-speaker, noisy, and reverberant conditions, external generalization,
and downstream applications such as Bengali meeting transcription and
speaker-aware summarization.

\section{Conclusion}
This work introduced BanglaMix-v1, a large-scale, speaker-disjoint Bengali
two-speaker speech-separation dataset with aligned clean references and four
maximum-overlap test variants. We established zero-shot baselines using
Conv-TasNet, DPRNN-TasNet, SepFormer, and MossFormer2, and selected
MossFormer2-SS-16k for full-parameter fine-tuning. Averaged across the four
test variants, fine-tuning improved SI-SDRi from 20.37 to 22.03~dB. These results show that Bengali-specific adaptation improves MossFormer2-SS-16k under the evaluated clean, single-channel, two-speaker conditions and establish BanglaMix-v1 as an initial benchmark for future Bengali speech-separation research.

\bibliographystyle{IEEEtran}
\bibliography{references}

\end{document}